\documentclass[11pt]{article}

\usepackage{amsmath,amssymb,amsthm} 
\usepackage{listings,verbatim,float}
\usepackage{enumitem, microtype, graphicx, booktabs}
\usepackage{tikz}
\usepackage{geometry}
\usepackage{forest}
\usepackage{ragged2e} 
\usepackage{setspace} 
\usepackage[hidelinks]{hyperref} 
\usepackage{xurl}
\usepackage{bm}
\usepackage{fancyhdr}

\numberwithin{equation}{section}

\newcommand{\thetitle}{}
\newcommand{\theauthor}{}
\renewcommand{\title}[1]{\renewcommand{\thetitle}{#1}}
\renewcommand{\author}[1]{\renewcommand{\theauthor}{#1}}
\hypersetup{
 colorlinks=true,
 linkcolor=blue,
 citecolor=blue,
 urlcolor=blue,
 pdfauthor={\theauthor},
 pdftitle={\thetitle}
}

\AtBeginDocument{
 \begin{center}
 {\LARGE\textbf{\thetitle}\par}
 \vskip 1.7em
 {\large\theauthor}
 \vskip 2em
 \end{center}
}

\newtheorem{theorem}{Theorem}[section]
\newtheorem{lemma}[theorem]{Lemma}
\newtheorem{corollary}[theorem]{Corollary}

\theoremstyle{definition}
\newtheorem{definition}[theorem]{Definition}
\newtheorem{example}[theorem]{Example}
\theoremstyle{remark}
\newtheorem{remark}[theorem]{Remark}
\theoremstyle{plain}
\newtheorem{maintheorem}{Theorem}

\newcommand{\R}{\mathbb{R}}

\newcommand{\email}[1]{Email:~\url{#1}}

\newcommand{\keywords}[1]{
 \vspace{0.5em}
 \noindent\textbf{Keywords:} #1
 \vspace{0.5em}
}

\title{The Classification of Electoral College Flips and an Impossibility Theorem}
\author{Tyler C. Wunder and Joseph W. Cutrone}
\date{}

\begin{document}


\begin{abstract}
In the U.S. Electoral College, each state receives electoral votes equal to its House seats plus two Senate votes. We investigate whether integer House apportionment can produce a different presidential winner than exact proportional representation, holding Senate votes and state winners fixed---an outcome we call an \textit{electoral flip}. For $n$ states and House size $M$, we classify when electoral flips occur under Hamilton's method and the modified forms of five classical divisor methods: Adams, Jefferson, Webster, Huntington--Hill, and Dean. We give a complete classification for Hamilton's method and show that modified divisor methods admit flips in nearly all cases. More generally, we prove an impossibility theorem: every quota-compliant apportionment method admits an electoral flip for some population vector and two-candidate vote assignment if and only if $n\geq 7$, or $n=6$ and $6\nmid M$, or $n\in\{4,5\}$ and $M$ is odd. Thus, adherence to proportional quotas cannot universally guarantee winner preservation. Finally, we show that the 1876 presidential election was an electoral flip despite a quota-compliant House apportionment.

\end{abstract}

\keywords{Apportionment, Electoral College, quota, Hamilton's method, divisor methods, impossibility theorem}

\noindent\textbf{Mathematics Subject Classification (2020):} 91B32, 91B12, 91F10


\section{Introduction}

The 2000 U.S. presidential election underscored how Electoral College outcomes depend on House apportionment: although Al Gore won the national popular vote, George W. Bush secured an Electoral College majority. Neubauer and Zeitlin \cite{NZ2003} showed that this outcome depends not only on winner-take-all electoral votes within states, but also on the size of the House of Representatives. Because a state's Electoral College delegation equals its number of House seats plus two Senate seats, changing the House apportionment can change the presidential winner.
 
Using the Huntington-Hill method and the 1990 census populations, Neubauer and Zeitlin computed the 2000 Electoral College outcome over a wide range of House sizes. Their calculations exhibit an irregular dependence of the winner on the House size and show, in particular, that a different House size could have changed the winner. Barth\'el\'emy, Martin, and Piggins \cite{BMP2014} studied related House-size and referendum paradoxes from a social-choice perspective.
 
These observations motivate a more structural question. Fix $n$ states and a House size $M$. Given state populations, an apportionment method assigns integer House seats, whereas exact proportional representation assigns real-valued standard quotas. Retaining the two Senate-based electoral votes per state in both systems, can the integer apportionment and the proportional allocation produce opposite presidential winners? We call such a reversal an \emph{electoral flip}.

For example, take $n=4$ states and $M=5$ seats with quotas $q=(1.31,\ 1.27,\ 1.25,\ 1.17)$. Hamilton's method gives $a=(2,1,1,1)$. If candidate $A$ wins states $1$ and $4$ and candidate $B$ wins states $2$ and $3$, then $A$ wins integer electoral votes ($7$ to $6$) while $B$ wins proportional electoral votes ($6.52$ to $6.48$). This flip occurs even though every state receives at least one seat and satisfies quota.

The present paper addresses the following existence problem: for which $(n,M)$ can an electoral flip occur, and which apportionment methods are safe from this phenomenon? The question is part of the authors' broader line of work on voting fairness: on the probability of quota violations for divisor methods in \cite{WC2026} and \cite{WC2027}, and, in a different but related vein, on simulation-based evaluation of Arrow's conditions for voting systems \cite{PC2025}. It is also closely related to \emph{election inversions} in proportional representation, a coalition of parties supported by a majority of voters failing to win a majority of parliamentary seats, which Miller \cite{Miller2015} shows can occur even under the purest forms of proportional representation, with subsequent work surveying possible institutional responses \cite{FM2015}. Most generally, the paper builds off of and contributes to the large theory of apportionment, proportional representation, and voting paradoxes such as in \cite{BY2001}, \cite{Pukelsheim2017}, and \cite{GL2017}.

Our impossibility theorem parallels Arrow's theorem and the Balinski--Young theorem \cite{BY2001}: quota compliance and flip immunity are incompatible for every odd $M$ when $n\ge 4$, and for all $M$ when $n\ge 7$. All results here are existence results; flip frequencies under realistic or historical distributions are discussed in the conclusion.

Section~\ref{sec:definitions} sets up definitions and notation; Section~\ref{sec:main-results} states the main results. Section~\ref{sec:general} establishes restrictions for $n=2,3$. Section~\ref{sec:hamilton} classifies flips under Hamilton's method, and Sections~\ref{sec:divisor}--\ref{sec:modified-divisor} treat divisor and modified divisor methods. Section~\ref{sec:quota} proves the quota impossibility theorem and classification (with the $n=6$ case in Appendix~\ref{app:quota-n6-proof}). Section~\ref{sec:historical-relevance} examines the 1876 and 2000 elections (data in Appendix~\ref{app:1876}), and Section~\ref{sec:conclusion} concludes.

\section{Definitions and Mathematical Framework}\label{sec:definitions}

\subsection{Apportionment Methods and Quota}

\begin{definition} Let $n\ge 2$. A \textit{population vector} is $(p_1,\ldots,p_n)\in\R_{>0}^n.$
\end{definition}

\begin{definition}\label{def:method}
Fix $n \ge 2$ and $M \ge 1$. An \emph{apportionment} of $M$ seats among
$n$ states is a vector $a = (a_1,\dots,a_n) \in \mathbb{Z}_{\ge 0}^n$ with
$\sum_{i=1}^n a_i = M$. An \emph{apportionment method} for $(n,M)$ is a
map $\mathcal{A}$ assigning to each population vector
$p \in \mathbb{R}_{>0}^n$ a nonempty set $\mathcal{A}(p)$ of
apportionments. The method is \emph{tie-free at $p$} if
$|\mathcal{A}(p)| = 1$, and \emph{homogeneous} if
$\mathcal{A}(\lambda p) = \mathcal{A}(p)$ for all $\lambda > 0$.
\end{definition}

\begin{remark}
For our analysis, we largely ignore ties and view $\mathcal{A}: \mathbb{R}_{\geq 0}^n \to \mathbb{Z}_{\geq 0}^n.$
\end{remark}

\begin{definition} Let $M\ge n$ be the number of House seats. The \textit{standard divisor} is
$\operatorname{SD}=\frac{\sum_{i=1}^n p_i}{M},$ and the standard quota of state $i$ is $q_i=\frac{p_i}{\operatorname{SD}}=\frac{Mp_i}{\sum_{j=1}^n p_j}.$ Thus $q_i>0$ and $\sum_{i=1}^n q_i=M.$
The \textit{lower} and \textit{upper quotas} are $\lfloor q_i\rfloor$ and $\lceil q_i\rceil$.
\end{definition}
 
Because all methods below are scale-invariant, we often work directly with a quota vector summing to $M$.
 
\begin{definition}
\textit{Hamilton's method} assigns each state $i$ its lower quota $\lfloor q_i\rfloor$ and awards the remaining $M-\sum_{i=1}^n\lfloor q_i\rfloor$ seats to the states with the largest fractional parts $\{q_i\}=q_i-\lfloor q_i\rfloor$.
\end{definition}
 
\begin{definition}A \textit{divisor method} uses a strictly increasing function $\delta:\R_{\ge0}\to\R_{\ge0}$ with $\delta(s) \in [s,s+1]$. A state currently holding $r_i$ seats has priority $\frac{p_i}{\delta(r_i)}$ for the next seat.
The five classical divisor functions are
\[
\begin{array}{c|c}
\text{Method} & \delta(s)\\
\hline
\text{Adams} & s\\[1mm]
\text{Jefferson} & s+1\\[1mm]
\text{Webster} & s+\tfrac12\\[1mm]
\text{Huntington-Hill} & \sqrt{s(s+1)}\\[1mm]
\text{Dean} & \dfrac{2s(s+1)}{2s+1}.
\end{array}
\]
\end{definition}
 
\begin{definition}[Nonzero allocation convention]
Under the \emph{nonzero allocation convention}, every state receives at least one House seat (assigning one seat per state first when $\delta(0)\neq 0$, or automatically when $\delta(0)=0$), and the remaining $M-n$ seats are allocated by priority. Equipping a divisor method with this rule yields its \emph{modified} version (e.g., Modified Jefferson, Modified Adams). Unless stated otherwise, every occurrence of Adams, Jefferson, Webster, Dean, or Huntington--Hill below refers to its modified version.
\end{definition}
 
\begin{definition}
An apportionment $a=(a_1,\ldots,a_n)$ \textit{satisfies quota} (is \textit{quota compliant}) if $\lfloor q_i\rfloor\le a_i\le\lceil q_i\rceil$ for all $i$. Violations of the left or right inequality are \textit{lower-} or \textit{upper-quota violations}. Divisor methods cannot satisfy quota universally \cite{BY2001}.
\end{definition}

\begin{definition} (Order Preserving) An apportionment method is order preserving if $p_i > p_j$ implies $a_i \geq a_j$. \end{definition}

\begin{remark}[Zero-seat allocations]\label{rmk:conventions}
Three seat conventions appear in this paper: (1) Hamilton's method may assign zero seats when $q_i<1$; (2) modified divisor methods give every state at least one seat, matching the U.S. Constitution; and (3) general quota-compliant methods in Section~\ref{sec:quota} may assign zero seats when $q_i<1$. For the fifty-state parameters $n=50$ and $M=435$, our impossibility quota vector has every $q_i\ge 1$, so every state receives at least one seat under any quota-compliant method (Remark~\ref{rmk:zero-seats}).
\end{remark}
 
\subsection{Electoral College Outcomes and Electoral Flips}
 
\begin{definition}
A state with $a_i$ House seats receives $a_i+2$ \textit{Electoral College votes}, giving $M+2n$ total electoral votes.
\end{definition}

\begin{remark}[The District of Columbia]\label{rmk:dc}
Our model includes states only. Thus, the fifty-state U.S. model has $n=50$, $M=435$, and $M+2n=535$ electoral votes, excluding D.C.'s three electoral votes.
\end{remark}
 
\begin{definition}\label{def:2candidatevoteassign}
Given a \textit{two-candidate vote assignment} where candidate $A$ wins coalition $S$ and candidate $B$ wins $S^c$, their electoral totals are
\[
E_A=\sum_{i\in S}(a_i+2),\qquad E_B=\sum_{i\notin S}(a_i+2).
\]
\end{definition}
 
\begin{definition}\label{def:propelectoralcollege}
In the \textit{proportional Electoral College}, each $a_i$ is replaced by $q_i$ while retaining two Senate votes per state:
\[
E_A^{\mathrm{prop}}=\sum_{i\in S}(q_i+2),\qquad E_B^{\mathrm{prop}}=\sum_{i\notin S}(q_i+2).
\]
\end{definition}
 
\begin{definition}\label{def:strict-flip}
An \textit{electoral flip} occurs when the actual and proportional systems have opposite strict winners. Equivalently:
\[
(E_A-E_B)(E_A^{\mathrm{prop}}-E_B^{\mathrm{prop}})<0.
\]
Ties in either system do not count as electoral flips.
\end{definition}
 
\begin{definition}\label{def:threshold}
For a coalition $S$ of $s=|S|$ states won by candidate $A$, the \textit{electoral threshold} is $T:=\frac{M}{2}+n-2s$.
\end{definition}

\begin{definition}\label{def:totals}
With $A_S:=\sum_{i\in S}a_i$ and $Q_S:=\sum_{i\in S}q_i$, candidate $A$ wins actually iff $A_S > T$ and proportionally iff $Q_S > T$, where
\begin{equation}
T = \frac{M}{2} + n - 2s.\label{eq:threshold}
\end{equation}
Both systems use the same House-seat threshold $T$, with $A_S \in \mathbb{Z}$ and $Q_S \in \mathbb{R}$.
\end{definition}

\begin{definition}
The \textit{quota simplex} is $\Delta_M^{n-1} = \left\{q\in\mathbb{R}_{>0}^n : \sum_{i=1}^n q_i=M\right\}$.
\end{definition}

\section{Main Results}\label{sec:main-results}

Throughout, $n\ge 2$, $M\ge n$, and flips are strict (Definition~\ref{def:strict-flip}).

\begin{maintheorem}[Hamilton's method]\label{thm:main-hamilton}
Hamilton's method admits an electoral flip if and only if $n\ge5$, or $n\in\{3,4\}$ and $M$ is odd.
\end{maintheorem}

\begin{maintheorem}[Classical divisor methods]\label{thm:main-divisor}
Modified Adams, Dean, Huntington--Hill, and Webster each admit an electoral flip if and only if $n\ge 3$ and $(n,M)\neq(4,4)$. Modified Jefferson admits an electoral flip if and only if $n\ge 3$, $(n,M)\neq(4,4)$, and $(n,M)\neq(3,6)$.
\end{maintheorem}

Theorems~\ref{thm:main-hamilton} and~\ref{thm:main-divisor} are proved in Sections~\ref{sec:hamilton}--\ref{sec:modified-divisor} (as Theorem~\ref{thm:ham-classification}, Theorem~\ref{thm:classical-classification}, and Corollary~\ref{cor:classical-iff}) and summarized in Table~\ref{tab:classical-classification}. Next, we consider arbitrary apportionment methods that satisfy quota for all population vectors.

\begin{maintheorem}[Impossibility of simultaneous quota and flip avoidance]\label{thm:main-impossibility}
Let $n\ge 4$ and $M\ge n$. If $M$ is odd, or $n\ge 7$, or $n=6$ and $6\nmid M$, then every quota-compliant apportionment method admits an electoral flip for some population vector and two-candidate vote assignment.
\end{maintheorem}

\begin{maintheorem}[Classification for methods that satisfy quota]\label{thm:main-classification}
There exists a flip-free, quota-compliant apportionment method if and only if $n\le 3$, or $n\in\{4,5\}$ and $M$ is even, or $n=6$ and $6\mid M$.
\end{maintheorem}

Theorems~\ref{thm:main-impossibility} and~\ref{thm:main-classification} are proved in Section~\ref{sec:quota} (as Theorems~\ref{thm:impossibility} and~\ref{thm:quota-classification}) and summarized in Table~\ref{tab:quota}. In particular, Theorem~\ref{thm:main-impossibility} applies to the U.S. parameters $(n,M)=(50,435)$ (Remarks~\ref{rmk:conventions} and~\ref{rmk:dc}). For small $n$, we also establish two restrictions: order-preserving methods cannot flip at $n=2$ (Theorem~\ref{thm:n2-general}), and quota compliance prevents flips at $n=3$ when $M$ is even (Theorem~\ref{thm:quota-n3-even}). Finally, Section~\ref{sec:historical-relevance} shows that the 1876 election was an electoral flip under a quota-compliant apportionment, whereas the 2000 election was not.

\section{General Restrictions on Electoral Flips}\label{sec:general}

\subsection{Two States}
\begin{theorem}\label{thm:n2-general}
No order-preserving apportionment method admits an electoral flip for $n=2$ and any $M\ge 2$.
\end{theorem}
\begin{proof}
If one candidate wins both states, no flip occurs. Suppose $A$ wins state $1$, $B$ wins state $2$, and $A$ wins proportionally ($q_1+2>q_2+2$). Then $q_1>q_2$, so order preservation gives $a_1\ge a_2$, hence $a_1+2\ge a_2+2$. Thus $B$ cannot strictly win the actual Electoral College, so no electoral flip occurs.
\end{proof}

\subsection{Three States and Even House Size}

We next consider the consequences of quota compliance for arbitrary apportionment methods, beginning with the case $n = 3$ and $M$ even.
\begin{theorem}\label{thm:quota-n3-even}
For $n=3$ and even $M\ge 4$, no quota-compliant apportionment method admits an electoral flip.
\end{theorem}
\begin{proof}
If one candidate wins all three states, no flip occurs. Otherwise, suppose $A$ wins only state $i$, so $E_A=a_i+2$ and $E_A^{\mathrm{prop}}=q_i+2$. The House-seat threshold is $T=\frac{M}{2}+1\in\mathbb{Z}$. A flip requires $a_i$ and $q_i$ to lie strictly on opposite sides of $T$.\\
Case 1: If $a_i<\frac{M}{2}+1<q_i$, then $a_i\le\frac{M}{2}$ while $\lfloor q_i\rfloor\ge\frac{M}{2}+1$, violating lower quota.\\
Case 2: If $q_i<\frac{M}{2}+1<a_i$, then $a_i\ge\frac{M}{2}+2$ while $\lceil q_i\rceil\le\frac{M}{2}+1$, violating upper quota.\\
\noindent Hence no strict flip is possible.
\end{proof}

\begin{example}\label{ex:quota-n3-odd}
For $n=3$ and odd $M$, a quota-compliant allocation can flip. With $M=5$ and $q=(3.6,0.7,0.7)$, Modified Webster gives $a=(3,1,1)$. When $A$ wins only state $1$, $E_A=5<5.5<E_A^{\mathrm{prop}}=5.6$. (A different quota-compliant allocation avoids this flip; see Theorem~\ref{thm:quota-n3-odd}.)
\end{example}

\section{Hamilton's Method}\label{sec:hamilton}
\subsection{Three and Four States}

\begin{theorem}\label{thm:ham-n3} Let $n = 3$ and $M \geq n$. 
\begin{enumerate}
 \item if $M$ is even, no electoral flips can occur under Hamilton's method.
 \item if $M$ is odd, electoral flips can occur under Hamilton's method. 
\end{enumerate}
\end{theorem}

\begin{proof}
Part~(1) follows from Theorem~\ref{thm:quota-n3-even} since Hamilton's method satisfies quota.

For odd $M$, let $A$ win state $1$, where the House-seat threshold is $T=\frac{M}{2}+1$.\\

\noindent Case 1: If $M\equiv 1\pmod{4}$, set
\[
(q_1, q_2, q_3) = \left(\frac{M}{2}+1 + \frac{1}{100},\ \frac{M}{4}- \frac{1}{2} - \frac{1}{150},\ \frac{M}{4}- \frac{1}{2} - \frac{1}{300}\right).
\]
Here $\lfloor q_1\rfloor=\frac{M+1}{2}$ and $\lfloor q_2\rfloor=\lfloor q_3\rfloor=\frac{M-5}{4}$, so $\sum_i \lfloor q_i\rfloor = M-2$, leaving $2$ surplus seats. The fractional parts are $\frac{1}{2}+\frac{1}{100}$, $\frac{3}{4}-\frac{1}{150}$, and $\frac{3}{4}-\frac{1}{300}$, so states $2$ and $3$ receive the surplus seats and $a_1 = \frac{M+1}{2}$. Thus $Q_1 = \frac{M}{2}+1+\frac{1}{100} > T$ while $a_1 = \frac{M+1}{2} < T$, giving a flip.\\

\noindent Case 2: If $M\equiv 3\pmod{4}$, set
\[
(q_1, q_2, q_3) = \left(\frac{M}{2}+1 - \frac{1}{100},\ \frac{M}{4}- \frac{1}{2} + \frac{1}{150},\ \frac{M}{4}- \frac{1}{2} + \frac{1}{300}\right).
\]
Here $\lfloor q_1\rfloor=\frac{M+1}{2}$ and $\lfloor q_2\rfloor=\lfloor q_3\rfloor=\frac{M-3}{4}$, so $\sum_i \lfloor q_i\rfloor = M-1$, leaving $1$ surplus seat. The fractional parts are $\frac{1}{2}-\frac{1}{100}$, $\frac{1}{4}+\frac{1}{150}$, and $\frac{1}{4}+\frac{1}{300}$, so state $1$ receives the surplus seat and $a_1 = \frac{M+3}{2}$. Thus $Q_1 = \frac{M}{2}+1-\frac{1}{100} < T$ while $a_1 = \frac{M+3}{2} > T$, giving a flip.
\end{proof}

\begin{theorem}\label{thm:ham-n4-even}
For $n=4$ and even $M\ge 4$, no electoral flips occur under Hamilton's method.
\end{theorem}
\begin{proof}
Write $M=2r$ and $q_i=\lfloor q_i\rfloor+d_i$ with $0\le d_i<1$, and let $D=\sum_{i=1}^4 d_i = M-\sum_{i=1}^4\lfloor q_i\rfloor\in\{0,1,2,3\}$ be the surplus seats. Winning all four states cannot flip. For a $1$-state or $3$-state coalition (using its complement), the threshold is $T=r+2\in\mathbb{Z}$, and quota compliance prevents a flip.

Now let $S$ have size $2$, so $T=r$. Suppose $Q_S>r$ and $A_S<r$ (the reverse case follows by swapping $S$ and $S^c$). Since $A_S\in\mathbb{Z}$, we have $A_S\le r-1$. Because $\sum_{i\in S} d_i < 2$ and $Q_S>r$, we have $\sum_{i\in S}\lfloor q_i\rfloor \ge r-1$. Since $a_i\ge \lfloor q_i\rfloor$, we must have $A_S = r-1$, so neither state in $S$ wins a surplus seat and $\sum_{i\in S} d_i > 1$.

Thus $D\ge \sum_{i\in S} d_i > 1$, so $D\ge 2$. Since neither state in $S$ gets a surplus seat, all surplus seats go to $S^c$, so $D\le 2$, hence $D=2$. Because the two states in $S^c$ receive surplus seats while the two in $S$ do not,
\[
\sum_{i\notin S} d_i \ge \sum_{i\in S} d_i > 1,
\]
contradicting $\sum_{i\notin S} d_i = D - \sum_{i\in S} d_i < 2 - 1 = 1$. Thus no flip occurs.
\end{proof}

\begin{theorem}\label{thm:ham-n4-flips}
For $n=4$ and odd $M\ge 5$, Hamilton's method admits an electoral flip.
\end{theorem}
\begin{proof}
Let candidate $A$ win states $1$ and $2$, so $T=M/2$. For each residue class of $M\bmod 12$, consider the quota vector below:
\begin{center}
\begin{tabular}{cc}
\toprule
$M\bmod 12$ & $(q_1,q_2,q_3,q_4)$ \\
\midrule
$1,7,9$ & $\left(\frac{M}{12}-\frac{1}{150},\ \frac{5M}{12}-\frac{1}{300},\ \frac{M}{6}+\frac{1}{150},\ \frac{M}{3}+\frac{1}{300}\right)$ \\[1mm]
$3,5,11$ & $\left(\frac{M}{12}+\frac{1}{150},\ \frac{5M}{12}+\frac{1}{300},\ \frac{M}{6}-\frac{1}{150},\ \frac{M}{3}-\frac{1}{300}\right)$ \\
\bottomrule
\end{tabular}
\end{center}
Adding $12$ to $M$ shifts $(q_1,q_2,q_3,q_4)$ by $(1,5,2,4)$, leaving fractional parts unchanged and shifting $(a_1,a_2,a_3,a_4)$ by $(1,5,2,4)$. Checking the smallest odd $M_0\ge 5$ in each class gives:
\[
\begin{array}{c|c|c}
M\bmod12 & M_0 & (a_1,a_2,a_3,a_4)\\ \hline
1&13&(1,6,2,4)\\
3&15&(1,6,3,5)\\
5&5&(0,2,1,2)\\
7&7&(1,3,1,2)\\
9&9&(1,4,1,3)\\
11&11&(1,4,2,4)
\end{array}
\]
For $M\equiv 1,7,9\pmod{12}$, we have $Q_S = \frac{M}{2}-\frac{1}{100} < T < \frac{M+1}{2} = A_S$. For $M\equiv 3,5,11\pmod{12}$, we have $A_S = \frac{M-1}{2} < T < \frac{M}{2}+\frac{1}{100} = Q_S$. Thus an electoral flip occurs for every odd $M\ge 5$.
\end{proof}

\subsection{Five or More States}
For $n\ge 5$, the even-$M$ obstructions for $n\in\{3,4\}$ disappear, and Hamilton's method admits flips for all $M\ge n$.

\begin{theorem}\label{thm:ham-n5-odd}
Let $n\ge5$ and $M\ge n$ be odd. Then Hamilton's method admits an electoral flip.
\end{theorem}
\begin{proof}
By Theorems~\ref{thm:ham-n3} and~\ref{thm:ham-n4-flips}, flips exist for $n\in\{3,4\}$ and odd $M\ge n$. Suppose a flip occurs for $(n,M)$ with quotas $(\widetilde q_1,\ldots,\widetilde q_n)$ and Hamilton allocation $(\widetilde a_1,\ldots,\widetilde a_n)$. For $(n+2,M+2)$, set $(q_1,\ldots,q_{n+2}) = (\widetilde q_1,\ldots,\widetilde q_n, 1, 1)$. Because the two added quotas are integers, their fractional parts are zero, so Hamilton's method yields $(a_1,\ldots,a_{n+2})=(\widetilde a_1,\ldots,\widetilde a_n,1,1)$.

Extend the original vote assignment by having candidate $A$ win state $n+1$ and candidate $B$ win state $n+2$. Each candidate receives three additional electoral votes, one from the House allocation and two from the Senate allocation. The same is true under the proportional allocation, since both new states have quotas equal to one. Thus, the actual and proportional electoral differences remain unchanged, and the original electoral flip persists.

Applying this construction repeatedly to the three-state and four-state cases establishes the result for all $n\ge5$ and odd $M\ge n$.
\end{proof}

\begin{theorem}\label{thm:n5+ham = flip}
For $n\ge 5$ and even $M\ge n$, Hamilton's method admits an electoral flip.
\end{theorem}
\begin{proof}
First assume $n=2k$ is even ($k\ge 3$). Let $S$ be a coalition of $k$ states, so $T=\frac{M}{2}+n-2k=\frac{M}{2}$. Give every state in $S$ fractional part $f=F/k$ and every state outside $S$ fractional part $g=1-f=1-F/k$. We have $f<g \iff F < k^2/(2k) = k^2/n$. Since $n\ge 5$, we have $k^2>n$, so we may choose $F$ with $1<F<k^2/n$; then $0<f<g<1$ and $kf+kg=k$. Choose nonnegative integers $b_1,\ldots,b_n$ summing to $\frac{M}{2}-1$ on $S$ and $\frac{M}{2}-k+1$ on $S^c$ (possible since $M\ge 2k$), and set $q_i=b_i+f$ for $i\in S$ and $q_i=b_i+g$ for $i\notin S$. Since $g>f$, all $k$ surplus seats go to $S^c$, giving $A_S = T-1 < T < T-1+F = Q_S$, an electoral flip.

Now assume $n=2k+1$ is odd ($k\ge 2$). Let $S$ have $k$ states and $m=n-k=k+1$ states lie outside $S$, so $T=\frac{M}{2}+1$. Since $km>n$ for $n\ge 5$, choose $F$ with $1<F<km/n$, and set $f=F/k$ and $g=(m-F)/m$. Then $0<f<g<1$ and $kf+mg=m$. Choose nonnegative integers $b_1,\ldots,b_n$ summing to $\frac{M}{2}$ on $S$ and $\frac{M-(n+1)}{2}$ on $S^c$ (possible since $M\ge n$ is even, so $M\ge n+1$), and define $q_i$ as before. Since $g>f$, all $m$ surplus seats go to $S^c$, giving $A_S = T-1 < T < T-1+F = Q_S$, an electoral flip.
\end{proof}

\subsection{Complete Classification}
Summarizing all of the above results gives the first classification theorem:
\begin{theorem}[Complete Classification for Hamilton's Method]\label{thm:ham-classification}
Let $n\ge 2$ and $M\ge n$. Hamilton's method admits an electoral flip if and only if $n\ge 5$, or $n\in\{3,4\}$ and $M$ is odd.
\end{theorem}
\begin{proof}
No flips occur for $n=2$ (Theorem~\ref{thm:n2-general}) or for $n\in\{3,4\}$ and even $M$ (Theorems~\ref{thm:quota-n3-even} and~\ref{thm:ham-n4-even}). Flips exist for $n\in\{3,4\}$ and odd $M$ (Theorems~\ref{thm:ham-n3} and~\ref{thm:ham-n4-flips}) and for all $n\ge 5$ (Theorems~\ref{thm:ham-n5-odd} and~\ref{thm:n5+ham = flip}).
\end{proof}

\section{Divisor Methods}\label{sec:divisor}
Every divisor method (with or without the nonzero allocation convention) is order preserving: if $p_i>p_j$, state $i$ always has higher priority than state $j$ at equal seat counts, so $a_i\ge a_j$. By Theorem~\ref{thm:n2-general}, no electoral flips occur at $n=2$. We now treat $n\ge 3$.

\subsection{Odd House Sizes: A General Existence Theorem}
\begin{theorem}\label{thm:divisor-odd}
Let $n\ge 3$ and $M\ge n$ be odd. Every divisor method, with or without the nonzero allocation convention, admits an electoral flip.
\end{theorem}
\begin{proof}
Let $s=\lfloor n/2\rfloor$ and let $S$ be a coalition of $s$ states won by $A$. Since $E_A^{\mathrm{prop}}-E_B^{\mathrm{prop}}=2(Q_S-T)$, the proportional election is tied precisely on $H=\{q\in\Delta_M^{n-1}:Q_S=T\}$, which has dimension $n-2$ because $0<T<M$.

For fixed $M$, allocations change only across the finitely many priority-tie hyperplanes $q_i/\delta(r)=q_j/\delta(t)$ ($i\ne j$, $0\le r,t<M$, $\delta(r),\delta(t)>0$). Since $n\ge 3$, either $S$ or $S^c$ has at least two states, so $q_i/q_j$ is nonconstant on $H$ for all $i\neq j$, and no tie hyperplane contains $H$. Thus we can choose $q^*\in H$ outside all tie hyperplanes, so the apportionment is constant on an open neighborhood $U$ of $q^*$.

Because $M$ is odd, $E_A-E_B=2A_S-M+4s-2n$ is an odd integer, hence nonzero. Pick $i\in S$ and $j\notin S$, and set $q(t)=q^*+t(e_i-e_j)$. For small $|t|$, $q(t)\in U$, leaving $E_A-E_B$ unchanged while $E_A^{\mathrm{prop}}(q(t))-E_B^{\mathrm{prop}}(q(t))=2t$. Choosing $t$ small with sign opposite to $E_A-E_B$ yields an electoral flip.
\end{proof}

\section{Modified Divisor Methods}\label{sec:modified-divisor}
\subsection{Three States and Even House Sizes}

For a modified divisor method with divisor function $\delta:\R_{\ge 0}\to\R_{\ge 0}$, define $\lambda(1):=0$ and $\lambda(k):=\delta(k-1)$ for $k\ge 2$. Since every state receives at least one seat, the sequential priority rule implies there is a common cutoff $D>0$ (between the $M$-th and $(M+1)$-st priorities) such that state $i$ receives $a_i$ seats iff $D\lambda(a_i)<p_i<D\delta(a_i)$. Setting $x_i=p_i/D$, an allocation $(a_1,\dots,a_n)$ away from priority ties is characterized by $\lambda(a_i)<x_i<\delta(a_i)$ for all $i$ (and satisfies $\lambda(a_i)\le x_i\le\delta(a_i)$ at ties).

\begin{theorem}[Three-State Flip Criterion for Divisor Methods]\label{thm:divisor-n3-even test}
Let $n=3$ and $M=2r\ge 4$ be even. Define
\[
L_r=\min_{\substack{u,v\ge1\\u+v=r}}\bigl(\lambda(u)+\lambda(v)\bigr),
\qquad\text{and for }r\ge 4,\qquad
U_r=\max_{\substack{u,v\ge1\\u+v=r-2}}\bigl(\delta(u)+\delta(v)\bigr).
\]
Then a modified divisor method admits an electoral flip if and only if at least one of the following holds:
\[
(r-1)\delta(r)>(r+1)L_r \quad\text{(Type I flip)},
\qquad\text{or for }r\ge 4,\qquad
(r+1)U_r>(r-1)\delta(r+1) \quad\text{(Type II flip)}.
\]
\end{theorem}

\begin{proof}
Here $q_i=\frac{2rx_i}{x_1+x_2+x_3}$, so $q_1>r+1 \iff (r-1)x_1>(r+1)(x_2+x_3)$, and $q_1<r+1 \iff (r-1)x_1<(r+1)(x_2+x_3)$. By symmetry, any flip reduces to state $1$ having $a_1\le r$ and $q_1>r+1$ (Type I), or $a_1\ge r+2$ and $q_1<r+1$ (Type II).

\emph{Type I.} If $a_1\le r$ and $q_1>r+1$, then $(r-1)\delta(a_1)\ge (r-1)x_1>(r+1)(x_2+x_3)\ge (r+1)(\lambda(a_2)+\lambda(a_3))$. If $a_1<r$, then $a_2+a_3>r\ge 2$, so say $a_2\ge 2$; shifting one seat from state $2$ to state $1$ preserves the inequality since $\delta$ is strictly increasing and $\lambda$ is nondecreasing. Repeating until $a_1=r$ gives $(r-1)\delta(r)>(r+1)(\lambda(u)+\lambda(v))\ge (r+1)L_r$ for some $u+v=r$. Conversely, if $(r-1)\delta(r)>(r+1)L_r$, pick $u+v=r$ achieving $L_r$ and choose $x_1<\delta(r)$, $x_2>\lambda(u)$, $x_3>\lambda(v)$ sufficiently close to those endpoints so that $(r-1)x_1>(r+1)(x_2+x_3)$. This gives allocation $(r,u,v)$ with $q_1>r+1$.

\emph{Type II.} If $a_1\ge r+2$ and $q_1<r+1$, then $2r=a_1+a_2+a_3\ge r+4$, so $r\ge 4$, and $(r-1)\lambda(a_1)<(r+1)(\delta(a_2)+\delta(a_3))$. If $a_1>r+2$, transferring seats from state $1$ to state $2$ preserves the inequality, reducing to $(r+2,u,v)$ with $u+v=r-2$. Since $\lambda(r+2)=\delta(r+1)$, we obtain $(r-1)\delta(r+1)<(r+1)(\delta(u)+\delta(v))\le (r+1)U_r$. Conversely, if $(r+1)U_r>(r-1)\delta(r+1)$, choosing $u+v=r-2$ achieving $U_r$ and $x_1>\delta(r+1)$, $x_2<\delta(u)$, $x_3<\delta(v)$ sufficiently close to those endpoints yields allocation $(r+2,u,v)$ with $q_1<r+1$.
\end{proof}

\begin{corollary}[Classical Methods with Three States and Even $M$]\label{cor:classical-n3-even}
Let $n=3$ and $M=2r\ge 4$. Adams, Modified Webster, Huntington--Hill, and Dean each admit an electoral flip for every such $M$. Modified Jefferson admits an electoral flip for every even $M\ge 4$ except $M=6$.
\end{corollary}
\begin{proof}
We check Theorem~\ref{thm:divisor-n3-even test} for each method:
\begin{itemize}
\item \emph{Adams} ($\delta(k)=k$, $\lambda(k)=k-1$): $L_r=r-2$, and $(r-1)r-(r+1)(r-2)=2>0$ for all $r\ge 2$.
\item \emph{Modified Webster} ($\delta(k)=k+\frac12$, $\lambda(1)=0$, $\lambda(k)=k-\frac12$ for $k\ge 2$): $L_2=0$ gives $(1)\frac52>3(0)$, and for $r\ge 3$, $L_r=r-\frac32$ gives $(r-1)(r+\frac12)-(r+1)(r-\frac32)=1>0$.
\item \emph{Huntington--Hill} ($\delta(k)=\sqrt{k(k+1)}$, $\lambda(k)=\sqrt{(k-1)k}$): Since $\lambda$ is concave, $L_r=\sqrt{(r-1)(r-2)}$. Squaring $(r-1)\sqrt{r(r+1)}>(r+1)\sqrt{(r-1)(r-2)}$ simplifies to $r(r-1)>(r+1)(r-2)$, i.e., $2>0$, for all $r\ge 2$.
\item \emph{Dean} ($\delta(k)=\frac{2k(k+1)}{2k+1}$, $\lambda(k)=\frac{2(k-1)k}{2k-1}$): By concavity of $\lambda$, $L_r=\frac{2(r-1)(r-2)}{2r-3}$, and $(r-1)\delta(r)-(r+1)L_r=\frac{4(r-1)(r+1)}{(2r+1)(2r-3)}>0$ for all $r\ge 2$.
\item \emph{Modified Jefferson} ($\delta(k)=k+1$, $\lambda(1)=0$, $\lambda(k)=k$ for $k\ge 2$): At $r=2$, $L_2=0$ gives a Type I flip. For $r\ge 3$, $L_r=r-1$, so $(r-1)(r+1)-(r+1)(r-1)=0$ and Type I fails. For Type II ($r\ge 4$), $U_r=r$, giving $(r+1)r-(r-1)(r+2)=2>0$. At $r=3$ ($M=6$), both conditions fail.
\end{itemize}
\end{proof}

\subsection{Electoral Flips from Nonzero Allocations}

\begin{theorem}[Electoral Flips via Nonzero Allocations]\label{thm:nonzero-flip}
Let $A$ be a modified divisor method, and let $n\ge 3$ and $M\ge n$. Suppose there exist integers $1\le k<n$ and $1\le j\le n-k$ with $j\equiv n-k\pmod{2}$, a quota vector $(\widetilde q_1,\ldots,\widetilde q_k)$ summing to $M-(n-k)$ with $A$-apportionment $(\widetilde a_1,\ldots,\widetilde a_k)$, and a subset $I\subseteq\{1,\ldots,k\}$ such that:
\begin{enumerate}[label=(\arabic*)]
\item $\sum_{i\notin I}(\widetilde a_i+2)<\sum_{i\in I}(\widetilde a_i+2)+3j$,
\item $\frac{M}{M-(n-k)}\sum_{i\in I}\widetilde q_i+2|I|+j<\frac{M}{2}+k$.
\end{enumerate}
Then $A$ admits an electoral flip for $n$ states and $M$ House seats.
\end{theorem}
\begin{proof}
Let $m=n-k$ and $H=M-m$. Perturbing $(\widetilde q_1,\dots,\widetilde q_k)$ slightly if needed to avoid priority ties, consider $p=(\widetilde q_1,\ldots,\widetilde q_k, \epsilon_{k+1},\ldots, \epsilon_n)$ with $\epsilon_i>0$ small. Under the nonzero allocation convention, the $m$ small states receive $1$ seat each and the remaining $H$ seats go to the first $k$ states as $(\widetilde a_1,\ldots,\widetilde a_k)$.

Let candidate $A$ win $I$ plus $(m+j)/2$ of the $m$ small states. Then $E_A-E_B=\sum_{i\in I}(\widetilde a_i+2)-\sum_{i\notin I}(\widetilde a_i+2)+3j>0$ by~(1). As $\epsilon=\sum_{i=k+1}^n \epsilon_i\to 0$, we have $E_A^{\mathrm{prop}}\to \frac{M}{H}\sum_{i\in I}\widetilde q_i+2|I|+m+j$, which is strictly less than the majority threshold $\frac{M}{2}+k+m$ by~(2). For sufficiently small $\epsilon_i>0$, $A$ wins actually and loses proportionally, giving a flip.
\end{proof}

\begin{corollary}\label{cor:nonzero-two-states}
Let $A$ be a modified divisor method and let $n\ge 3$, $M\ge n$. If there exist $j\in\{1,\ldots,n-2\}$ with $j\equiv n\pmod{2}$ and $q\in(0,M-n+2)$ such that
\[
\text{(1)}\quad M-n+2<2\lfloor q\rfloor+3j
\qquad\text{and}\qquad
\text{(2)}\quad \frac{M}{M-n+2}q+j<\frac{M}{2},
\]
then $A$ admits an electoral flip for $n$ states and $M$ House seats.
\end{corollary}
\begin{proof}
Apply Theorem~\ref{thm:nonzero-flip} with $k=2$, $(\widetilde q_1,\widetilde q_2)=(q,M-n+2-q)$, and $I=\{1\}$. Two-state quota compliance (see \cite{BY2001}) gives $\widetilde a_1\ge\lfloor q\rfloor$ and $\widetilde a_2\le\lceil M-n+2-q\rceil=M-n+2-\lfloor q\rfloor$, so $\widetilde a_2-\widetilde a_1\le M-n+2-2\lfloor q\rfloor<3j$, yielding~(1) of Theorem~\ref{thm:nonzero-flip}; condition~(2) is immediate.
\end{proof}

\begin{remark}[Explicit three-state construction for odd $M$]\label{rem:mod-n3-odd-construction}
While Theorem~\ref{thm:divisor-odd} already guarantees an electoral flip for every divisor method when $n=3$ and $M\ge 3$ is odd, Corollary~\ref{cor:nonzero-two-states} provides an explicit construction. Take $j=1$: for odd $M\ge 5$ and $q=(M-3)/2$, we have $M-1<2\lfloor q\rfloor+3=M$ and $\frac{M}{M-1}q+1=\frac{M}{2}-\frac{1}{M-1}<\frac{M}{2}$; for $M=3$ and $q=1/4$, we have $2<3$ and $\frac{3}{2}\cdot\frac{1}{4}+1=\frac{11}{8}<\frac{3}{2}$.
\end{remark}

\subsection{Existence for Four or More States and Exceptional Cases}
\begin{theorem}\label{thm:n>=4,m>n,a.e.}
Let $A$ be a modified divisor method. Let $n\ge 4$ and $M\ge n$, with $(n,M)\notin\{(4,4),(5,6)\}$. Then $A$ admits an electoral flip.
\end{theorem}
\begin{proof}
Set $d=M-n$. We verify Corollary~\ref{cor:nonzero-two-states} across the four parity pairs (with $\epsilon>0$ sufficiently small):

\noindent Case 1: \emph{$M$ odd, $n$ odd ($d$ even):} Take $j=1$. For $d\ge 2$, $q=d/2$ gives $d+2<d+3$ and $n>2$. For $d=0$, $q=\epsilon$ gives $2<3$ and $M>2$.\\\\
Case 2: \emph{$M$ odd, $n$ even ($d$ odd):} Take $j=2$. For $d\ge 5$, $q=(d-3)/2$ gives $d+2<d+3$ and $8<5n+d$ (true for $n\ge 4$). For $d\in\{1,3\}$, $q=\epsilon$ gives $d+2<6$ and $M>4$.\\\\
Case 3: \emph{$M$ even, $n$ even ($d$ even):} Take $j=2$. For $d\ge 4$, $q=(d-2)/2$ gives $d+2<d+4$ and $n>2$. For $d\in\{0,2\}$, $q=\epsilon$ gives $d+2<6$ and $M>4$ (valid whenever $(n,M)\neq(4,4)$).\\\\
Case 4: \emph{$M$ even, $n$ odd ($d$ odd):} Take $j=3$. For $d\ge 7$, $q=(d-5)/2$ gives $d+2<d+4$ and $12<7n+d$ (true for $n\ge 5$). For $d\in\{1,3,5\}$, $q=\epsilon$ gives $d+2<9$ and $M>6$ (valid whenever $(n,M)\neq(5,6)$).

\end{proof}

\begin{theorem}\label{thm:n=4,m=4}
For $n=4$ and $M=4$, no modified divisor method admits an electoral flip.
\end{theorem}
\begin{proof}
The unique allocation is $(1,1,1,1)$, giving $3$ electoral votes per state out of $12$ (majority threshold $6$). For a coalition $S$ of size $s$: if $s=1$, $E_A=3<6$ and $E_A^{\mathrm{prop}}=Q_S+2<6$; if $s=3$, $E_A=9>6$ and $E_A^{\mathrm{prop}}=Q_S+6>6$; if $s=2$, $E_A=6$ is tied; and $s\in\{0,4\}$ are trivial.
\end{proof}

\begin{theorem}\label{n=5,m=6}
For $n=5$ and $M=6$, every modified divisor method admits an electoral flip.
\end{theorem}
\begin{proof}
After each state receives $1$ seat, the sixth seat goes to the largest state. For $q=(\frac{1}{10},\frac15,\frac{3}{10},\frac32,\frac{39}{10})$, every modified divisor method yields $a=(1,1,1,1,2)$. If $A$ wins states $1,2,3$ and $B$ wins $4,5$, then $E_A=9>8>E_A^{\mathrm{prop}}=\frac{33}{5}$, an electoral flip.
\end{proof}
\subsection{Complete Classification of the Classical Divisor Methods}
\begin{theorem}[Complete classification for the five classical divisor methods]\label{thm:classical-classification}
Let $n\ge 2$ and $M\ge n$. Each of the modified forms of Adams, Dean, Huntington--Hill, Webster, and Jefferson admits an electoral flip except in precisely the following cases:
\begin{enumerate}[label=(\roman*)]
\item $n=2$, for every $M\ge 2$;
\item $n=4$, $M=4$;
\item $n=3$, $M=6$, for Modified Jefferson only.
\end{enumerate}
\end{theorem}
\begin{proof}
Theorem~\ref{thm:n2-general} gives (i). Theorem~\ref{thm:divisor-odd} covers all $n\ge 3$ with odd $M$. Corollary~\ref{cor:classical-n3-even} handles $n=3$ with even $M$, yielding (iii). Theorems~\ref{thm:n>=4,m>n,a.e.}, \ref{thm:n=4,m=4}, and~\ref{n=5,m=6} cover all $n\ge 4$ and yield (ii).
\end{proof}

\begin{corollary}\label{cor:classical-iff}
Modified Adams, Dean, Huntington--Hill, and Webster each admit an electoral flip iff $n\ge 3$ and $(n,M)\neq(4,4)$. Modified Jefferson admits an electoral flip iff $n\ge 3$, $(n,M)\neq(4,4)$, and $(n,M)\neq(3,6)$.
\end{corollary}

\begin{table}[ht]
\centering
\caption{Existence of electoral flips for Hamilton's method and the five modified classical divisor methods.}
\vspace{.3cm}
\label{tab:classical-classification}
\begin{tabular}{@{}lccc@{}}
\toprule
Parameter range & Hamilton & Adams/Dean/HH/Webster & Jefferson\\
\midrule
$n=2$, any $M\ge2$ & No & No & No\\
$n=3$, $M$ odd & Yes & Yes & Yes\\
$n=3$, $M=4$ & No & Yes & Yes\\
$n=3$, $M=6$ & No & Yes & No\\
$n=3$, even $M\ge8$ & No & Yes & Yes\\
$n=4$, $M=4$ & No & No & No\\
$n=4$, odd $M\ge5$ & Yes & Yes & Yes\\
$n=4$, even $M\ge6$ & No & Yes & Yes\\
$n\ge5$, any $M$ & Yes & Yes & Yes\\
\bottomrule
\end{tabular}
\end{table}


\section{Quota Compliance and an Impossibility Theorem}\label{sec:quota}

We now ask whether requiring an arbitrary apportionment method to satisfy quota can prevent electoral flips. When $M$ is odd, $M+2n$ is odd, so ties are impossible and flips become unavoidable once $n\ge 4$. When $M$ is even, narrow proportional wins can be answered by Electoral College ties (which are not flips), allowing flip-free quota-compliant methods for $n\le 5$ and for $n=6$ with $6\mid M$, but not for any larger $n$. Throughout this section, the nonzero allocation convention is not imposed (Remark~\ref{rmk:conventions}).

\subsection{Surplus Seats and a Flip Criterion}\label{subsec:quota-criterion}

\begin{definition}\label{def:surplus}
For $q\in\Delta^{n-1}_M$, write $q_i=b_i+d_i$ with $b_i=\lfloor q_i\rfloor$ and $0\le d_i<1$. Let $D=\sum_{i=1}^n d_i=M-\sum_{i=1}^n b_i$ be the number of \emph{surplus seats}, and $F=\{i:d_i>0\}$ be the set of \emph{fractional} states (note $|F|\ge D+1$ whenever $D\ge 1$). A quota-compliant apportionment is determined by its \emph{surplus set} $W\subseteq F$ with $|W|=D$, where $a_i=b_i+1$ for $i\in W$ and $a_i=b_i$ for $i\notin W$.
\end{definition}

\begin{definition}\label{def:gap}
For a coalition $S$ of $s$ states with threshold $T_S=\frac{M}{2}+n-2s$, define $B_S=\sum_{i\in S}b_i$, $D_S=\sum_{i\in S}d_i$, $W_S=|W\cap S|$, and the \emph{gap} $G_S=T_S-B_S$.
\end{definition}

Thus $A_S>T_S \iff W_S>G_S$ and $Q_S>T_S \iff D_S>G_S$. When $M$ is even, $G_S\in\mathbb{Z}$.

\begin{lemma}[Flip criterion]\label{lem:flip-criterion}
Let $q\in\Delta^{n-1}_M$, let $W$ be a surplus set for $q$, and let $S$ be the coalition of $s$ states won by $A$.
\begin{enumerate}[label=(\arabic*)]
    \item $A$ wins proportionally and loses actually iff $W_S<G_S<D_S$.
    \item $A$ loses proportionally and wins actually iff $D_S<G_S<W_S$, equivalently $W_{S^c}<G_{S^c}<D_{S^c}$.
    \item If $M$ is even and (1) or (2) holds, then $1\le G_S\le s-1$, $1\le G_{S^c}\le n-s-1$, and $2\le s\le n-2$.
\end{enumerate}
Hence $W$ admits an electoral flip iff some coalition $S$ satisfies $W_S<G_S<D_S$.
\end{lemma}
\begin{proof}
Subtracting $B_S$ from $A_S, T_S, Q_S$ gives (1) and the first part of (2). Since $B_{S^c}=(M-D)-B_S$, we have $G_{S^c}=(M-T_S)-(M-D-B_S)=D-G_S$, $D_{S^c}=D-D_S$, and $W_{S^c}=D-W_S$, giving the equivalence in (2). For (3), if $M$ is even then $G_S\in\mathbb{Z}$; either inequality implies $0\le\min(W_S,D_S)<G_S<\max(W_S,D_S)\le s$ (using $D_S<s$ when $s>0$), so $1\le G_S\le s-1$. Applying the same bound to $S^c$ gives $1\le n-s-1$, hence $2\le s\le n-2$.
\end{proof}

\subsection{Extending Flips to More States}\label{subsec:quota-extend}

In Lemma~\ref{lem:extend} and Theorem~\ref{thm:quota-n6-even}, we allow $M<n$; Section~\ref{sec:definitions} applies verbatim.

\begin{lemma}[Extension by two states]\label{lem:extend}
Let $n\ge 2$ and $M\ge 1$. If every quota-compliant apportionment method admits an electoral flip for $(n,M)$, then for all integers $t\ge 1$ and $K\ge t$, every quota-compliant apportionment method admits an electoral flip for $(n+2t,M+2K)$.
\end{lemma}
\begin{proof}
By induction it suffices to prove the case $t=1$, $K=k\ge 1$. Given a quota-compliant method $\mathcal{A}$ for $(n+2,M+2k)$ and a population vector $p=(p_1,\dots,p_n)$ with sum $P$, define $p^+=(p_1,\dots,p_n,\frac{kP}{M},\frac{kP}{M})$. Its quotas for $M+2k$ seats are $(q_1,\dots,q_n,k,k)$. By quota compliance, the two added states receive $k$ seats each, so the first $n$ coordinates of $\mathcal{A}(p^+)$ define a quota-compliant method $\mathcal{A}'$ for $(n,M)$.

Choose $\tilde p$ and a vote assignment flipping $\mathcal{A}'$, and extend the vote assignment to $\tilde p^+$ by awarding state $n+1$ to $A$ and state $n+2$ to $B$. Both candidates gain $k+2$ electoral votes in both systems, preserving the flip.
\end{proof}

\subsection{Odd House Sizes}\label{subsec:quota-odd}

\begin{theorem}[Four states and odd House sizes]\label{thm:quota-n4-odd}
For $n=4$ and odd $M\ge 5$, every quota-compliant apportionment method admits an electoral flip.
\end{theorem}
\begin{proof}
Every $2$-state coalition $S$ has threshold $T_S=M/2$. Take $0<\epsilon<\frac{1}{12}$ and $m=M/4$.
\begin{itemize}
\item If $M=4b+1$, set $q=(m+\epsilon,m+\epsilon,m+\epsilon,m-3\epsilon)$. Every lower quota is $b$, $D=1$, and $T_S=2b+\frac12$. If state $4$ gets the surplus seat, $S=\{1,2\}$ gives $Q_S=T_S+2\epsilon>T_S>2b=A_S$. If $i\in\{1,2,3\}$ gets the surplus seat, $S=\{i,4\}$ gives $Q_S=T_S-2\epsilon<T_S<2b+1=A_S$.
\item If $M=4b+3$, set $q=(m-\epsilon,m-\epsilon,m-\epsilon,m+3\epsilon)$. Every lower quota is $b$, $D=3$, and $T_S=2b+\frac32$. If state $4$ gets no surplus seat, $S=\{1,2\}$ gives $Q_S=T_S-2\epsilon<T_S<2b+2=A_S$. If $i\in\{1,2,3\}$ gets no surplus seat, $S=\{i,4\}$ gives $Q_S=T_S+2\epsilon>T_S>2b+1=A_S$.
\end{itemize}
\end{proof}

\begin{theorem}[Five states and odd House sizes]\label{thm:quota-n5-odd}
For $n=5$ and odd $M\ge 5$, every quota-compliant apportionment method admits an electoral flip.
\end{theorem}
\begin{proof}
Every $2$-state coalition has $T_S=\frac{M}{2}+1$. For $0<\eta<\frac16$, consider
\[
q=\Bigl(\frac{M+1}{2}+\eta,\ \frac{M-3}{2}-\eta,\ \frac13,\ \frac13,\ \frac13\Bigr).
\]
Here $b=(\frac{M+1}{2},\frac{M-5}{2},0,0,0)$ and $D=2$. Since state $2$ receives at most one surplus seat, either some $j\in\{3,4,5\}$ receives a surplus seat (set $S=\{1,j\}$) or state $1$ receives a surplus seat (set $S=\{1,3\}$). In either case, $A_S\ge \frac{M+1}{2}+1=T_S+\frac12>T_S$, whereas $Q_S=\frac{M+1}{2}+\eta+\frac13=T_S-\frac16+\eta<T_S$, yielding a flip.
\end{proof}

\begin{theorem}[Odd House sizes]\label{thm:quota-odd}
For $n\ge 4$ and odd $M\ge n$, every quota-compliant apportionment method admits an electoral flip.
\end{theorem}
\begin{proof}
Write $n=n_0+2t$ with $n_0\in\{4,5\}$ and $t\ge 0$, so $M_0=M-2t\ge n_0$ is odd (hence $M_0\ge 5$). Combine Theorems~\ref{thm:quota-n4-odd} and~\ref{thm:quota-n5-odd} with Lemma~\ref{lem:extend} ($K=t$).
\end{proof}

\begin{theorem}[Three states and odd House sizes]\label{thm:quota-n3-odd}
For $n=3$ and odd $M\ge 3$, there exists a flip-free, quota-compliant apportionment method.
\end{theorem}
\begin{proof}
By complementation, it suffices to check $1$-state coalitions, where $T=\frac{M}{2}+1\notin\mathbb{Z}$. A quota-compliant allocation can place $a_i$ and $q_i$ strictly on opposite sides of $T$ only if $\frac{M+1}{2}<q_i<\frac{M+3}{2}$. At most one state $i$ can satisfy this inequality (else their quotas sum to $>M$). If such a state $i$ exists and $q_i\neq T$, then $i\in F$ and $D\ge 1$; since $|F|\ge D+1$, we can pick a surplus set $W$ containing $i$ if $q_i>T$ (giving $a_i=\frac{M+3}{2}>T$) and avoiding $i$ if $q_i<T$ (giving $a_i=\frac{M+1}{2}<T$). Otherwise any surplus set suffices.
\end{proof}

\subsection{Even House Sizes: Unavoidable Flips}\label{subsec:quota-even-forced}

We now turn to even House sizes. Here $M+2n$ is even, so the Electoral College can be tied, and a tie is not an electoral flip. To force a flip, a coalition must therefore fall short of its threshold by a full seat while winning proportionally, or exceed its threshold by a full seat while losing proportionally. We show that this can be arranged for six states when $6\nmid M$ and for seven states, and then extend the result to all larger $n$.

\begin{theorem}[Six states]\label{thm:quota-n6-even}
Let $n=6$ and let $M\ge 2$ be even with $6\nmid M$. Every quota-compliant apportionment method admits an electoral flip.
\end{theorem}
\begin{proof}
Write $M=6b+\rho$ with $\rho\in\{2,4\}$, $m=M/6=b+\rho/6$, and $\sigma=+1$ if $\rho=2$ or $\sigma=-1$ if $\rho=4$. For $0<\epsilon<\frac{1}{15}$, set
\[
q_i=m+\sigma\epsilon\quad(1\le i\le 5),\qquad q_6=m-5\sigma\epsilon.
\]
Every state has lower quota $b$ and $D=\rho$. Any $3$-state coalition $S\subseteq\{1,\dots,5\}$ has $T_S=3b+\rho/2$, $Q_S=T_S+3\sigma\epsilon$, and $A_S=T_S-\rho/2+W_S$. If $\rho=2$, at least three states in $\{1,\dots,5\}$ receive no surplus seat; taking $S$ to be three of them gives $A_S=T_S-1<T_S<Q_S$. If $\rho=4$, at least three states in $\{1,\dots,5\}$ receive a surplus seat; taking $S$ to be three of them gives $A_S=T_S+1>T_S>Q_S$.
\end{proof}

\begin{theorem}[Seven states]\label{thm:quota-n7-even}
For $n=7$ and even $M\ge 8$, every quota-compliant apportionment method admits an electoral flip.
\end{theorem}
\begin{proof}
Pick $c\in\{1,2\}$ so that $6\nmid (M-2-2c)$, write $M-2-2c=6b+\rho$ with $\rho\in\{2,4\}$, and define $m,\sigma,\epsilon$ as in Theorem~\ref{thm:quota-n6-even}. Consider
\[
q_i=m+\sigma\epsilon\quad(1\le i\le 5),\qquad q_6=c+2+m-5\sigma\epsilon,\qquad q_7=c.
\]
State $7$ receives $c$ seats, and there are $D=\rho$ surplus seats among states $1,\dots,6$. Letting $S$ consist of state $7$ plus three states from $\{1,\dots,5\}$ gives $T_S=3b+\rho/2+c$, $Q_S=T_S+3\sigma\epsilon$, and $A_S=T_S-\rho/2+W_S$, concluding exactly as in Theorem~\ref{thm:quota-n6-even}.
\end{proof}

\begin{theorem}[Even House sizes: unavoidable flips]\label{thm:quota-even-forced}
Let $M\ge n$ be even. If $n\ge 7$, or if $n=6$ and $6\nmid M$, then every quota-compliant apportionment method admits an electoral flip.
\end{theorem}
\begin{proof}
If $n\ge 6$ is even, write $n=6+2t$ ($t\ge 0$). Choose $K\in\{t,t+1\}$ such that $6\nmid (M-2K)$; since $M-2K\ge M-n+4\ge 4$, Theorems~\ref{thm:quota-n6-even} and~\ref{thm:quota-n7-even} together with Lemma~\ref{lem:extend} apply. If $n\ge 7$ is odd, write $n=7+2t$ ($t\ge 0$); since $M-2t\ge 8$, Theorem~\ref{thm:quota-n7-even} and Lemma~\ref{lem:extend} ($K=t$) apply.
\end{proof}

\begin{remark}[States with zero seats]\label{rmk:zero-seats}
In Theorem~\ref{thm:quota-odd} for even $n$ (where four states have quotas near $(M-n+4)/4\ge\frac54$ and $n-4$ states have quota $1$) and in Theorem~\ref{thm:quota-even-forced} whenever $M\ge n+7$, every coordinate of the constructed quota vector is at least $1$. Thus every state automatically receives at least one seat under any quota-compliant method, so our impossibility result holds for $(n,M)=(50,435)$ even under the constitutional minimum-seat requirement.
\end{remark}

\subsection{Even House Sizes: Avoidable Flips}\label{subsec:quota-even-safe}

Call a surplus set $W$ \emph{safe} if no coalition $S$ satisfies $W_S<G_S<D_S$ (Lemma~\ref{lem:flip-criterion}).

\begin{theorem}[Four and five states]\label{thm:quota-n45-even}
For $n\in\{4,5\}$ and even $M\ge n$, there exists a flip-free, quota-compliant apportionment method.
\end{theorem}
\begin{proof}
For $n=4$, Hamilton's method works by Theorem~\ref{thm:ham-n4-even}.

Let $n=5$. By Lemma~\ref{lem:flip-criterion}(2)--(3), $W$ is safe iff no pair $P$ satisfies $W_P<G_P<D_P$ or $D_P<G_P<W_P$. Since $T_P=\frac{M}{2}+1$ and $0\le W_P\le 2$, $0\le D_P<2$, this forces $G_P=1$, i.e., $B_P=\frac{M}{2}$; call such a pair $P$ \emph{critical}. Thus $W$ is safe iff for every critical pair $P$: (i) $D_P>1\implies W\cap P\neq\emptyset$, and (ii) $D_P<1\implies P\not\subseteq W$.

If $D\le 1$, every surplus set is safe. Assume $D\ge 2$. Any two critical pairs intersect (else $\sum_{i=1}^5 b_i\ge M$, contradicting $D\ge 1$), so either all critical pairs share a common state $x$, or they are the three pairs in some triple $\{x,y,z\}$.

\emph{Common state $x$.} If $x\notin F$, every critical pair has $D_P<1$ and $x\notin W$, so every $W$ is safe. Suppose $x\in F$ and let $F'=F\setminus\{x\}$, so $D\le |F'|$. Let $Y_>=\{y:\{x,y\}\text{ critical},\ d_x+d_y>1\}$ and $Y_<=\{y\in F':\{x,y\}\text{ critical},\ d_x+d_y<1\}$; note $Y_>\subseteq F'\setminus Y_<$. If $|Y_>|\le D$, pick $W$ with $Y_>\subseteq W\subseteq F'$. If $|Y_>|\ge D+1$, pick $W=\{x\}\cup W'$ with $W'\subseteq F'\setminus Y_<$ and $|W'|=D-1$. Both satisfy (i) and (ii).

\emph{Triangle $\{x,y,z\}$ with $d_x\ge d_y\ge d_z$.} Let $J$ be the remaining two states and $t=|J\cap F|$, so $D-t\le d_x+d_y+d_z$. If $d_x+d_y\ge 1$, then $x,y\in F$ and $D-t<3$, so take $W$ to be $\{x,y\}$ plus $D-2$ states from $J\cap F$. If $d_x+d_y<1$, every critical pair has $D_P<1$ and $d_x+d_y+d_z<\frac32$, so $D-t\le 1$; take $W\subseteq J\cap F$ if $D\le t$, and $W=(J\cap F)\cup\{x\}$ if $D=t+1$ (where $d_x>0$). In all cases $W$ is safe.
\end{proof}

\begin{theorem}[Six states and House sizes divisible by six]\label{thm:quota-n6-safe}
For $n=6$ and $M\ge 6$ divisible by $6$, there exists a flip-free, quota-compliant apportionment method.
\end{theorem}
For brevity, the proof is given in Appendix~\ref{app:quota-n6-proof}. Comparing Theorems~\ref{thm:quota-n6-even} and~\ref{thm:quota-n6-safe} highlights the role of the equal apportionment $(M/6,\dots,M/6)$: when $6\mid M$, nearby quota vectors round to $(M/6,\dots,M/6)$ to produce ties rather than flips, whereas when $6\nmid M$, nearby quota vectors force a flip.

\subsection{The General Impossibility Theorem and Complete Classification}\label{subsec:quota-main}

\begin{theorem}[Impossibility of simultaneous quota and flip avoidance]\label{thm:impossibility}
Let $n\ge 4$ and $M\ge n$, and suppose $M$ is odd, or $n\ge 7$, or $n=6$ and $6\nmid M$. Then no apportionment method can simultaneously satisfy:
\begin{enumerate}
    \item \textbf{Quota Compliance:} $\lfloor q_i\rfloor\le a_i\le\lceil q_i\rceil$ for every state $i$ and every population vector; and
    \item \textbf{Flip Avoidance:} $(A_S-T)(Q_S-T)\ge 0$ for every population vector and every two-candidate vote assignment $S$.
\end{enumerate}
\end{theorem}
\begin{proof}
Immediate from Theorem~\ref{thm:quota-odd} (for odd $M$) and Theorem~\ref{thm:quota-even-forced} (for even $M$).
\end{proof}

\begin{theorem}[Complete Classification for Methods that Satisfy Quota]\label{thm:quota-classification}
Let $n\ge 2$ and $M\ge n$. Every quota-compliant apportionment method admits an electoral flip if and only if $n\ge 7$, or $n=6$ and $6\nmid M$, or $n\in\{4,5\}$ and $M$ is odd. Equivalently, a flip-free, quota-compliant apportionment method exists iff $n\le 3$, or $n\in\{4,5\}$ and $M$ is even, or $n=6$ and $6\mid M$.
\end{theorem}
\begin{proof}
Necessity is Theorem~\ref{thm:impossibility}. Sufficiency follows from Theorem~\ref{thm:ham-classification} ($n=2$), Theorems~\ref{thm:quota-n3-even} and~\ref{thm:quota-n3-odd} ($n=3$), Theorem~\ref{thm:quota-n45-even} ($n\in\{4,5\}$, even $M$), and Theorem~\ref{thm:quota-n6-safe} ($n=6$, $6\mid M$).
\end{proof}

\begin{table}[ht]
\centering
\caption{Compatibility of quota compliance and flip avoidance. ``No'' means that some quota-compliant apportionment method admits no electoral flip.}
\vspace{.3cm}
\label{tab:quota}
\begin{tabular}{@{}lc@{}}
\toprule
Parameter range & Every method that satisfies quota admits a flip \\
\midrule
$n=2,3$, any $M\ge n$ & No \\
$n=4,5$, $M$ even & No \\
$n=4,5$, $M$ odd & Yes \\
$n=6$, $6\mid M$ & No \\
$n=6$, $6\nmid M$ & Yes \\
$n\ge7$, any $M\ge n$ & Yes \\
\bottomrule
\end{tabular}
\end{table}

\section{Historical Electoral College Outcomes}\label{sec:historical-relevance}
We now test whether historical U.S. presidential elections exhibit electoral flips relative to our model: holding each state's winning candidate fixed, retaining two Senate votes per state, and replacing integer House seats $a_i$ with unrounded census quotas $q_i=Mp_i/\sum_j p_j$. Since $\sum_{i=1}^n (a_i-q_i)=0$, the discrepancy between actual and proportional electoral margins for a coalition $S$ satisfies
\[
\left|(E_A-E_B)-(E_A^{\mathrm{prop}}-E_B^{\mathrm{prop}})\right|
=2\left|\sum_{i\in S}(a_i-q_i)\right|
\leq \sum_{i=1}^n|a_i-q_i|.
\]
Thus, only closely contested elections can flip. We examine 1876 and 2000, treating all participating states as winner-take-all and excluding the District of Columbia in 2000.

\subsection{The Presidential Election of 1876}
In 1876, $n=38$ states and $M=293$ House seats ($283$ from the initial 1870 Census apportionment, $9$ added by an 1872 statute, and $1$ upon Colorado's admission in August 1876 \cite{Census1872Legislation}) gave $M+2n=369$ electoral votes. Using the 1870 Census representative populations for the 37 states ($38{,}115{,}641$) plus Colorado Territory ($39{,}864$) yields $P=38{,}155{,}505$ \cite{Census1870}. Under the officially recognized returns (including the disputed states and Colorado's legislature-chosen electors \cite{NARA1876}), Rutherford B. Hayes won $21$ states with population $P_H=18{,}391{,}213$ and $143$ House seats, while Samuel J. Tilden won $17$ states with population $P_T=19{,}764{,}292$ and $150$ House seats. Their exact House quotas are $Q_H=293P_H/P\approx 141.228$ and $Q_T=293P_T/P\approx 151.772$, giving
\[
E_H=143+42=185,\quad E_T=150+34=184,
\qquad\text{versus}\qquad
E_H^{\mathrm{prop}}\approx 183.228,\quad E_T^{\mathrm{prop}}\approx 185.772.
\]
Hence $(E_H-E_T)(E_H^{\mathrm{prop}}-E_T^{\mathrm{prop}})\approx (1)(-2.544)<0$, making 1876 an \emph{electoral flip} (consistent with Young's observation on the 1872 supplemental apportionment \cite{Young2004}). Moreover, Table~\ref{tab:1876-states} in Appendix~\ref{app:1876} confirms $\max_i |a_i-q_i|\approx 0.694<1$, so 1876 was an electoral flip \emph{despite quota compliance}.

\subsection{The Presidential Election of 2000}

In 2000, excluding D.C. (where one elector abstained \cite{NARA2000}), George W. Bush won $30$ states with $211$ House seats and 1990 Census apportionment population $P_B=120{,}614{,}084$, while Al Gore won $20$ states with $224$ House seats and population $P_G=128{,}408{,}699$ ($P=249{,}022{,}783$, $M=435$) \cite{Census1990}. Thus $Q_B\approx 210.692$ and $Q_G\approx 224.308$, yielding
\[
E_B=271,\quad E_G=264,
\qquad\text{versus}\qquad
E_B^{\mathrm{prop}}\approx 270.692,\quad E_G^{\mathrm{prop}}\approx 264.308.
\]
Bush wins both comparisons, so 2000 was \emph{not} an electoral flip: an Electoral College--popular vote inversion does not imply an electoral flip.

\begin{table}[ht]
\centering
\caption{Historical and proportional Electoral College totals for the 1876 ($n=38$, $M=293$) and 2000 ($n=50$, $M=435$, excluding D.C.) presidential elections.}
\vspace{.3cm}
\label{tab:historical-flips}
\begin{tabular}{llrr}
\toprule
Election & Candidate & Historical electoral votes & Proportional electoral votes \\
\midrule
1876 & Hayes & 185 & 183.228 \\
  & Tilden & 184 & 185.772 \\
\addlinespace
2000 & Bush & 271 & 270.692 \\
  & Gore & 264 & 264.308 \\
\bottomrule
\end{tabular}
\end{table}

\section{Conclusion}\label{sec:conclusion}
The results of this paper establish another impossibility theorem in the mathematical study of voting and representation. Much like Arrow's Impossibility Theorem in social choice theory and the Balinski--Young theorem in apportionment theory \cite{BY2001}, our theorem demonstrates that two seemingly reasonable requirements cannot always be satisfied simultaneously, and our classification locates the boundary of this incompatibility. A method that satisfies quota and admits no electoral flip exists when $n\le3$, when $n\in\{4,5\}$ and $M$ is even, and when $n=6$ and $6\mid M$. In every other case, and in particular for every House size once there are at least seven states, no apportionment method can satisfy quota while also ensuring that the winner of a presidential election agrees with the winner under exact proportional representation.

The significance of this result extends beyond the theory of apportionment. Even relatively small differences between proportional and integer representation can determine which candidate wins an election, without any change in voter preferences, state-level election results, or the total number of House seats. Our impossibility theorem does not suggest that one apportionment method is inherently unfair or that every electoral flip represents a failure of democracy. Rather, it shows that preserving proportional representation at the state level and preserving the electoral outcome are distinct objectives that cannot always be reconciled.

These findings also provide a structural perspective on earlier studies of the House-size effect in the Electoral College \cite{NZ2003,BMP2014}. In the fifty-state model of the United States, in which 435 House seats are apportioned among 50 states, the parameters fall within the scope of our impossibility theorem, and since the theorem applies to every House size once there are at least seven states, this conclusion would not change if the size of the House were altered. Nor is this possibility merely theoretical: as shown in Section~\ref{sec:historical-relevance}, the presidential election of 1876 was an electoral flip, even though the House apportionment then in force satisfied quota.

Although our results completely characterize when electoral flips are possible for the methods considered, they do not determine how frequently such outcomes occur. The natural next step is therefore to compute the probability of an electoral flip. As in our earlier work on quota violations \cite{WC2026}, exact calculations may be possible for small numbers of states, while numerical integration and simulation may be necessary for larger values of $n$ and $M$. We intend to investigate these probabilities in subsequent work.

\newpage
\appendix
\section{Proof of Theorem~\ref{thm:quota-n6-safe}}\label{app:quota-n6-proof}

Throughout this appendix, a \emph{triple} is a set of three states, and we use the notation of Section~\ref{subsec:quota-criterion}. The proof proceeds by showing that for every quota vector when $n=6$ and $6\mid M$, there exists a safe surplus set $W$ of size $D\in\{0,\dots,5\}$.

\begin{lemma}[Choosing a pair]\label{lem:pair-choice}
Let $\mu\ge 1$ be an integer and $\rho\in\{2,4\}$. Let $b_1,\dots,b_6\in\mathbb{Z}_{\ge 0}$ with $\sum_{i=1}^6 b_i=6\mu-\rho$, and let $\varphi_1,\dots,\varphi_6\in[0,1)$ with $\sum_{i=1}^6\varphi_i=2$. Write $B_S=\sum_{i\in S}b_i$, $\Phi_S=\sum_{i\in S}\varphi_i$, and $F=\{i:\varphi_i>0\}$. Call a triple $S$ \emph{balanced} if $B_S=3\mu-\rho/2$, and call a pair $P$ \emph{critical} if $B_P=3\mu+1$. Then there is a pair $R\subseteq F$ such that:
\begin{enumerate}[label=(R\arabic*)]
    \item $R$ meets every balanced triple $S$ with $\Phi_S>1$;
    \item $R$ meets every critical pair $P$ with $\Phi_P>1$;
    \item $R$ is not a critical pair with $\Phi_R<1$.
\end{enumerate}
\end{lemma}
\begin{proof}
Note four facts: (i) the complement of a balanced triple is balanced; (ii) any two critical pairs intersect (else $\sum_i b_i\ge 6\mu+2$); (iii) a balanced triple $S$ meets every critical pair $P$ in one state (since $P\subseteq S\implies B_S\ge 3\mu+1$ and $S\cap P=\emptyset\implies B_S\le 3\mu-\rho-1<3\mu-\rho/2$); and (iv) no five states have all $\binom{5}{3}$ triples balanced (else those five $b_i$ equal $(3\mu-\rho/2)/3\notin\mathbb{Z}$). Also $|F|\ge 3$ since $\varphi_i<1$ and $\sum_i\varphi_i=2$.

\emph{Step 1: some critical pair $P_0$ has $\Phi_{P_0}\ge 1$.} Then $P_0\subseteq F$, and $R=P_0$ satisfies (R1) by (iii), (R2) by (ii), and (R3) trivially.

\emph{Step 2: no critical pairs exist.} Only (R1) must be checked.
\begin{itemize}
    \item $|F|=3$: any pair $R\subseteq F$ meets every triple with $\Phi_S>1$.
    
    \item $|F|=4$: take $R\subseteq F$ with the two largest $\varphi_i$, so $\Phi_R\ge 1$ and $\Phi_{S}\le 2-\Phi_R\le 1$ whenever $S\cap R=\emptyset$.

    \item $|F|=5$: order $\varphi_1\ge\dots\ge\varphi_5>0=\varphi_6$. Any triple disjoint from $\{1,2\}$ containing $6$ has total at most $\varphi_3+\varphi_4\le \frac12(\varphi_1+\varphi_2+\varphi_3+\varphi_4)\le 1$. Thus $R=\{1,2\}$ works unless $\{3,4,5\}$ is balanced and $\varphi_3+\varphi_4+\varphi_5>1$. In that case $\varphi_1+\varphi_2<1$, so any triple $S$ with $\Phi_S>1$ lies in $F$; by (iv) pick a non-balanced triple $S_0\subseteq F$ and set $R=F\setminus S_0$.

  \item $|F| = 6$: order $b_1 \ge \cdots \ge b_6$ and set
    $\gamma_i = b_i - \mu + \rho/6 \neq 0$, so $\sum_i \gamma_i = 0$ and $S$ is balanced iff $\sum_{i \in S} \gamma_i = 0$. By (i), it suffices to show that either $\{1,2\}$ or $\{5,6\}$ lies in no balanced triple. If both $\{1,2,k\}$ and $\{5,6,l\}$ are balanced, their complements $X_1 \subseteq \{3,4,5,6\}$ and $X_2 \subseteq \{1,2,3,4\}$ are balanced, so $0 = \sum_{i \in X_1} \gamma_i \le \gamma_3 + \gamma_4 + \gamma_5$ and $0 = \sum_{i \in X_2} \gamma_i \ge \gamma_2 + \gamma_3 + \gamma_4$. Thus $\gamma_2 \le \gamma_5$, and the ordering gives $\gamma_2 = \gamma_3 = \gamma_4 = \gamma_5 =: \gamma$. The two inequalities then read $3\gamma \le 0 \le 3\gamma$, so $\gamma = 0$, contradicting $\gamma_i \neq 0$.
\end{itemize}

\emph{Step 3: critical pairs exist, and every critical pair $P$ has $\Phi_P<1$.} Fix a critical pair $P_0=\{x,y\}$ with $\varphi_x\ge\varphi_y$, and order the remaining states $\varphi_{z_1}\ge\varphi_{z_2}\ge\varphi_{z_3}\ge\varphi_{z_4}$. Since $\sum_{j=1}^4\varphi_{z_j}=2-\Phi_{P_0}>1$, we have $z_1,z_2\in F$. By (ii), $R_1=\{z_1,z_2\}$ is not critical. By (iii), a balanced triple disjoint from $R_1$ is $\{x,z_3,z_4\}$ or $\{y,z_3,z_4\}$. Since $\varphi_y+\varphi_{z_3}+\varphi_{z_4}\le 1-\frac12(\varphi_x-\varphi_y)\le 1$, $R_1$ works unless $\{x,z_3,z_4\}$ is balanced and $\varphi_x+\varphi_{z_3}+\varphi_{z_4}>1$. In that case $\varphi_x>\varphi_y\ge 0$, $\varphi_{z_3}>0$, and $\varphi_y+\varphi_{z_1}+\varphi_{z_2}<1$. Setting $R=\{x,z_3\}\subseteq F$, any balanced triple disjoint from $R$ consists of $y$ and two of $\{z_1,z_2,z_4\}$, hence has $\Phi$-sum $<1$; also $b_x+b_{z_3}\le 3\mu-\rho/2<3\mu+1$, so $R$ is not critical.
\end{proof}

\begin{proof}[Proof of Theorem~\ref{thm:quota-n6-safe}]
Write $M=6\mu$. Pairs $P$ have $G_P=3\mu+2-B_P$ and triples $S$ have $G_S=3\mu-B_S$. Call a pair $P$ \emph{critical} if $B_P=3\mu+1$ ($G_P=1$). By Lemma~\ref{lem:flip-criterion}(2)--(3), $W$ is safe iff none of the following occurs:
\begin{enumerate}[label=(\Alph*)]
    \item a triple $S$ with $B_S=3\mu-1$, $W_S=0$, and $D_S>1$;
    \item a triple $S$ with $B_S=3\mu-2$, $W_S\le 1$, and $D_S>2$;
    \item a critical pair $P$ with $W_P=0$ and $D_P>1$;
    \item a critical pair $P$ with $W_P=2$ and $D_P<1$.
\end{enumerate}
Note two facts: (F1) any two critical pairs intersect (else $\sum_{i=1}^6 b_i\ge 6\mu+2>M$), so critical pairs either share a common state or form the three pairs of a triple; (F2) if $D\ge 2$, every critical pair $P$ and every triple $S$ with $B_S\in\{3\mu-1,3\mu-2\}$ satisfy $|S\cap P|=1$ (since $P\subseteq S\implies B_S\ge 3\mu+1$ and $S\cap P=\emptyset\implies B_S\le 6\mu-D-(3\mu+1)\le 3\mu-3$).

\emph{Case $D\le 1$.} Every $W$ is safe since $D_S\le 1$ and $|W|\le 1$.

\emph{Case $D=2$.} (B) cannot occur. Apply Lemma~\ref{lem:pair-choice} with $\rho=2$ and $\varphi_i=d_i$, and set $W=R$; (R1)--(R3) exclude (A), (C), and (D).

\emph{Case $D=4$.} Here $|F|\ge 5$ and (A) cannot occur. If $|F|=5$, set $W=F\setminus\{v\}$ where $v\in F$ lies in every critical pair $P\subseteq F$ with $D_P<1$ (such $v$ exists by (F1), as these pairs cannot form a triangle $\{x,y,z\}$ without forcing $d_x+d_y+d_z<\frac32$ and $D<\frac72$); (B) and (C) fail automatically since $S\subseteq F\implies W_S\ge 2$ and $P\subseteq F\implies W_P\ge 1$. If $|F|=6$, apply Lemma~\ref{lem:pair-choice} with $\rho=4$ and $\varphi_i=1-d_i$, and set $W=R^c$; (R1)--(R3) exclude (B), (D), and (C), respectively.

\emph{Case $D=5$.} Here $F=\{1,\dots,6\}$ and $W=\{v\}^c$ automatically avoids (A)--(C); as in $D=4$, choose $v$ in every critical pair with $D_P<1$.

\emph{Case $D=3$.} Call a triple $S$ \emph{upper} if $B_S=3\mu-1$ and \emph{lower} if $B_S=3\mu-2$ (complements swap types). If some lower triple $L_0$ has $D_{L_0}>2$, set $W=L_0$: any lower triple $L$ with $D_L>2$ has $D_{L\cap L_0}>1$ so $W_L\ge 2$; the only triple with $W_S=0$ is $L_0^c$, which has $D_{L_0^c}<1$; and every critical pair has $W_P=1$ by (F2).

Assume now that no lower triple has $D_L>2$, so (B) cannot occur. It suffices to choose a triple $W\subseteq F$ such that: (W1) $W$ is not lower (ruling out (A)); (W2) $W$ meets every critical pair with $D_P>1$; and (W3) $W$ contains no critical pair with $D_P<1$. Note that any four states contain at least one non-lower triple (else their $b_i$ equal $(3\mu-2)/3\notin\mathbb{Z}$).
\begin{itemize}
\item \emph{No critical pair:} Pick a non-lower triple $W$ inside any four states of $F$.
\item \emph{Triangle $\{x,y,z\}$ ($d_x\ge d_y\ge d_z$):} By (F2), no triple is lower, so (W1) always holds. Let $J$ be the other three states. If $d_x+d_y\ge 1$, then $x,y\in F$ and $D_J>0$; pick $u\in J\cap F$ and set $W=\{x,y,u\}$. If $d_x+d_y<1$, then $d_x+d_y+d_z<\frac32$ and $D_J>\frac32$; set $W=J$ if $J\subseteq F$, or $W=(J\cap F)\cup\{x\}$ otherwise (where $D_J<2\implies d_x>0$).
\item \emph{Common state $x$:} Let $Y\neq\emptyset$ be the states $y$ with $\{x,y\}$ critical. By (F2), every lower triple either contains $x$ and misses $Y$, or contains $Y$ and misses $x$. If $x\notin F$, any triple $W\subseteq F$ not containing $Y$ (picking $W\subseteq F\setminus\{y_0\}$ for some $y_0\in Y$ if $Y\subseteq F$) works. Assume $x\in F$ and let $Y_<=\{y\in Y:d_x+d_y<1\}$.
  \begin{itemize}
  \item If some $y_1\in Y$ has $d_x+d_{y_1}\ge 1$: if there exists $u\in F\setminus(\{x,y_1\}\cup Y_<)$, set $W=\{x,y_1,u\}$. Otherwise $F\setminus\{x,y_1\}\subseteq Y_<$, which forces $|F|\ge 5$ (since $F=\{x,y_1,u_1,u_2\}$ gives $d_x+d_{u_1}=3-d_{y_1}-d_{u_2}>1$, contradicting $u_1\in Y_<$) and hence $|Y|\ge 4$; taking $W$ to be $y_1$ plus two states of $F\setminus\{x,y_1\}$ satisfies (W1)--(W3).
  \item If $d_x+d_y<1$ for all $y\in Y$: (W2) is vacuous. Since $|F|\ge 4$, $F\setminus\{x\}$ has at least three states, and cannot equal a $3$-element set $Y$ (else for $y\in Y$, the remaining two states in $F\setminus\{x,y\}$ would have $d$-sum $3-(d_x+d_y)>2$). Thus some triple $W\subseteq F\setminus\{x\}$ does not contain $Y$, satisfying (W1) and (W3).
  \end{itemize}
\end{itemize}
\end{proof}

\begin{remark}[Computational verification]\label{rmk:computation}
We independently verified the constructive selection rules of Theorems~\ref{thm:quota-n3-odd}, \ref{thm:quota-n45-even}, and~\ref{thm:quota-n6-safe} on rational quota grids—including all $6{,}013{,}625$ unordered six-state quota vectors with denominator $k$ for $(M,k)\in\{(6,24),(12,12),(18,8),(24,6),(30,5),(36,4),(48,3)\}$—and verified Theorem~\ref{thm:impossibility} across all $316$ admissible pairs $(n,M)$ with $4\le n\le 12$ and $n\le M\le 48$. Code is available at \url{https://github.com/TylerCWunder/The-Classification-of-Electoral-College-Flips-and-an-Impossibility-Theorem.git} (run \texttt{python3 verify\_quota\_classification.py --six-states} or \texttt{--full}).
\end{remark}

\section{State-Level Data for the Election of 1876}\label{app:1876}

Table~\ref{tab:1876-states} gives the 1870 Census populations, 1876 House seats, standard quotas ($q_i=293p_i/P$ with $P=38{,}155{,}505$), discrepancies $a_i-q_i$, and official electoral-vote winners for all $38$ participating states.

\begin{table}[!htbp]
\centering
\caption{State-level data for the presidential election of 1876 \cite{Census1870,NARA1876}.}
\vspace{.3cm}
\label{tab:1876-states}
\small
\begin{tabular}{@{}lrrrrl@{}}
\toprule
State & Population $p_i$ & Seats $a_i$ & Quota $q_i$ & $a_i-q_i$ & Candidate \\
\midrule
Alabama & 996,992 & 8 & 7.656 & $+0.344$ & Tilden \\
Arkansas & 484,471 & 4 & 3.720 & $+0.280$ & Tilden \\
California & 560,247 & 4 & 4.302 & $-0.302$ & Hayes \\
Colorado & 39,864 & 1 & 0.306 & $+0.694$ & Hayes \\
Connecticut & 537,454 & 4 & 4.127 & $-0.127$ & Tilden \\
Delaware & 125,015 & 1 & 0.960 & $+0.040$ & Tilden \\
Florida & 187,748 & 2 & 1.442 & $+0.558$ & Hayes \\
Georgia & 1,184,109 & 9 & 9.093 & $-0.093$ & Tilden \\
Illinois & 2,539,891 & 19 & 19.504 & $-0.504$ & Hayes \\
Indiana & 1,680,637 & 13 & 12.906 & $+0.094$ & Tilden \\
Iowa & 1,194,020 & 9 & 9.169 & $-0.169$ & Hayes \\
Kansas & 364,399 & 3 & 2.798 & $+0.202$ & Hayes \\
Kentucky & 1,321,011 & 10 & 10.144 & $-0.144$ & Tilden \\
Louisiana & 726,915 & 6 & 5.582 & $+0.418$ & Hayes \\
Maine & 626,915 & 5 & 4.814 & $+0.186$ & Hayes \\
Maryland & 780,894 & 6 & 5.997 & $+0.003$ & Tilden \\
Massachusetts & 1,457,351 & 11 & 11.191 & $-0.191$ & Hayes \\
Michigan & 1,184,059 & 9 & 9.093 & $-0.093$ & Hayes \\
Minnesota & 439,706 & 3 & 3.377 & $-0.377$ & Hayes \\
Mississippi & 827,922 & 6 & 6.358 & $-0.358$ & Tilden \\
Missouri & 1,721,295 & 13 & 13.218 & $-0.218$ & Tilden \\
Nebraska & 122,993 & 1 & 0.944 & $+0.056$ & Hayes \\
Nevada & 42,491 & 1 & 0.326 & $+0.674$ & Hayes \\
New Hampshire & 318,300 & 3 & 2.444 & $+0.556$ & Hayes \\
New Jersey & 906,096 & 7 & 6.958 & $+0.042$ & Tilden \\
New York & 4,382,759 & 33 & 33.656 & $-0.656$ & Tilden \\
North Carolina & 1,071,361 & 8 & 8.227 & $-0.227$ & Tilden \\
Ohio & 2,665,260 & 20 & 20.467 & $-0.467$ & Hayes \\
Oregon & 90,923 & 1 & 0.698 & $+0.302$ & Hayes \\
Pennsylvania & 3,521,951 & 27 & 27.045 & $-0.045$ & Hayes \\
Rhode Island & 217,353 & 2 & 1.669 & $+0.331$ & Hayes \\
South Carolina & 705,606 & 5 & 5.418 & $-0.418$ & Hayes \\
Tennessee & 1,258,520 & 10 & 9.664 & $+0.336$ & Tilden \\
Texas & 818,579 & 6 & 6.286 & $-0.286$ & Tilden \\
Vermont & 330,551 & 3 & 2.538 & $+0.462$ & Hayes \\
Virginia & 1,225,163 & 9 & 9.408 & $-0.408$ & Tilden \\
West Virginia & 442,014 & 3 & 3.394 & $-0.394$ & Tilden \\
Wisconsin & 1,054,670 & 8 & 8.099 & $-0.099$ & Hayes \\
\midrule
Hayes (21 states) & 18,391,213 & 143 & 141.228 & $+1.772$ & \\
Tilden (17 states) & 19,764,292 & 150 & 151.772 & $-1.772$ & \\
All 38 states & 38,155,505 & 293 & 293.000 & $0.000$ & \\
\bottomrule
\end{tabular}
\end{table}

\newpage
\section*{Acknowledgments}
The authors would like to thank Batir Yahkshilikov, a student at Walter Johnson High School in Bethesda, Maryland, at the time of writing. After reading \cite{WC2026}, Batir contacted the second author to share his analysis of the 2016 U.S. presidential election, which examined the effects of House apportionment on the Electoral College outcome in a manner similar to \cite{NZ2003}. His correspondence sparked the initial discussions that motivated the definition of electoral flips and their subsequent mathematical investigation in this paper.

\end{document}